\documentclass[twocolumn,showpacs,preprintnumbers,amsmath,amssymb,superscriptaddress]{revtex4-1}

\usepackage{graphicx}
\usepackage{dcolumn}
\usepackage{bm}
\usepackage{tabularx}
\usepackage{makecell}
\usepackage{braket}
\usepackage{lipsum}
\usepackage{ulem}
\usepackage{amsmath,amssymb}
\newcolumntype{M}{>{\centering\arraybackslash}m{1.85cm}}
\usepackage[export]{adjustbox}
\usepackage{float}
\usepackage{xcolor}
\usepackage[multiple]{footmisc}
\usepackage{color}   
\usepackage{hyperref}
\usepackage{subcaption}
\hypersetup{
	colorlinks=true, 
	linktoc=all,     
	linkcolor=blue,  
}

\makeatother

\newcommand\T{\rule{0pt}{3ex}}       
\newcommand\B{\rule[-1.5ex]{0pt}{0pt}} 

\begin{document}

 	\title{ Shell-model study for weak interaction rates of $rp$-process waiting point nuclei }

	\author{Shweta Sharma}
\altaffiliation{Present address: Variable Energy Cyclotron Centre, Kolkata - 700064, INDIA}
	\address{Department of Physics, Indian Institute of Technology Roorkee, Roorkee 247667, India}

	\author{Praveen C. Srivastava}
	\email{Corresponding author: praveen.srivastava@ph.iitr.ac.in}
	\address{Department of Physics, Indian Institute of Technology Roorkee, Roorkee 247667, India}

	\author{Toshio Suzuki}
	\address{Department of Physics, College of Humanities and Sciences, Nihon University, Sakurajosui 3, Setagaya-ku,  Tokyo 156-8550, Japan}
    \address{School of Physics, Beihang University, 37 Xueyuan Road, Haidian District, Beijing 100191, People's Republic of China}
	\date{\hfill \today}
	\begin{abstract}
In this work, the weak interaction rates for $rp$-process waiting-point nuclei, i.e., $^{64}$Ge, $^{68}$Se, $^{72}$Kr, $^{76}$Sr, $^{80}$Zr, $^{84}$Mo, $^{88}$Ru, $^{92}$Pd, $^{96}$Cd, and $^{100}$Sn are calculated using shell-model. The JUN45 and GWBXG effective interactions are used for the shell-model calculations  of excitation energies and Gamow-Teller transition probabilities for these waiting-point nuclei. The contribution from thermally populated excited states is added to investigate the influence of these excited states on the total decay rate of $rp-$ process nuclei.  Moreover, the competition between $\beta^+$ and electron capture processes is studied for these waiting-point nuclei.
  
	\end{abstract}

	\pacs{}
	\maketitle

	\section{Introduction}

The nucleosynthesis processes such as $r-$ (rapid neutron capture), $s-$ (slow neutron capture) and $rp-$ (rapid proton capture) processes play a fundamental role in the synthesis of nuclei heavier than iron. Among these, the $r-$ and $s-$ processes are responsible for the synthesis of the nuclei on the neutron-rich side of the Segr\'e chart  \cite{burbidge1957, cameron1957, arnould2007}. However, the $rp-$ process is responsible for the synthesis of the medium-to-heavy proton-rich nuclei with mass number approximately $A \leq 107$ \cite{wallace1981, schatz1998}. The $rp-$process occurs in hot and dense stellar environments such as accreting neutron stars and X-ray bursts \cite{woosley2004,strohmayer2006}. These X-ray bursts are believed to occur due to thermal nuclear explosions on the surface of neutron stars in close binary star systems. In the binary star systems, the accretion of nuclear matter, mostly hydrogen and helium, onto the neutron star makes the crust proton-rich. This hydrogen-rich matter gets settled in the deeper part of the neutron star crust, which increases the temperature and pressure of the crust and leads to the rapid proton capture process \cite{wallace1981,schatz2001}. In the $rp$-process, the nuclei 
capture proton and move towards the proton-rich side. This proton capture process 
continues until further capture is not possible and the nucleus 
decays by emitting $\beta^{+}$ to the nucleus with a lower proton number,
in order for further continuation of 
the $rp-$ process.

The $rp-$process path depends mainly on three processes, i.e., proton capture, photo-disintegration and beta decay \cite{langanke2003,parikh2013}. The competition between these processes determines the rate of the nucleosynthesis process and the final abundance pattern of nuclei in the astrophysical environment. Since the proton capture process dominates in these processes, the $rp-$ process path occurs on the proton-rich side of the Segr\'e chart.

The occurrence of the waiting-point nuclei is an important aspect of the $rp-$ process. These are the nuclei where the $rp-$ process stops due to relatively long beta-decay half-lives and small proton separation energies, which stop further proton captures. As a result, the nucleosynthesis flow is delayed until beta decay occurs, making the weak interaction rates of these nuclei critically important for modeling the overall timescale and final yields of the $rp$-process \cite{fisker2008,parikh2013}. The properties of these waiting-point nuclei decide whether the $rp$-process nucleosynthesis further continues or stops. Main examples of waiting-point nuclei are $^{64}$Ge, $^{68}$Se, $^{72}$Kr, $^{76}$Sr, $^{80}$Zr, $^{84}$Mo, $^{88}$Ru, $^{92}$Pd, $^{96}$Cd, and $^{100}$Sn \cite{schatz2001}.

The $rp$-process occurs 
on the proton-rich side far from the valley of stability where the experimental data is sparse. Although the terrestrial weak interaction rates for some of these nuclei are well known and measured experimentally. There still needs to 
evaluate the weak interaction rates for these nuclei in stellar environments more accurately. Recently, Chen {\it et al.} \cite{chen2024} employed the projected shell model (PSM) with extended quasiparticle configurations to study the weak interaction rates for several $rp$-process waiting-point nuclei. Their results highlight the importance of thermal population of excited states and show enhanced electron capture contributions at high temperatures and densities, leading to reduced effective stellar half-lives. In high-temperature, high-density astrophysical conditions, thermally populated excited states of nuclei significantly contribute to the overall weak interaction rates \cite{fuller1980,langanke2003}. 

Therefore, accurate theoretical modeling of the weak interaction rates under stellar conditions, including thermal population of nuclear states 
is crucial. Additionally, in high-density astrophysical environments, electron capture (EC) processes can compete with or even dominate over $\beta^+$ decay, particularly at higher temperatures and electron chemical potentials. Thus, a comprehensive evaluation of  the stellar weak interaction rates must include both $\beta^+$ decay and electron capture contributions from all relevant nuclear states. Several theoretical approaches have been developed to calculate these rates, such as the Quasiparticle Random Phase Approximation (QRPA) \cite{moller2003} and the Projected Shell Model (PSM) \cite{sun2004}. In this work, we employ the interacting shell model (ISM), which has proven to be a powerful and accurate framework for the study of
the nuclear structure and weak interaction properties, particularly for nuclei near closed shells \cite{caurier2005}.

In this work, a comprehensive shell-model study of weak interaction rates for the waiting-point nuclei involved in the $rp$-process is done. In section \ref{form}, the formalism for the stellar weak interaction rates is given briefly.
Section \ref{result} focuses on the results and explanation 
of the weak interaction rates in hot and dense stellar environments.
In the end, a summary and conclusion are given
in Section \ref{Conclusion}.

\section{ Formalism for stellar weak interaction rates} \label{form}

The formalism for the weak interaction rates in the hot and dense stellar environments \cite{fuller1980,fuller19821,fuller19822,fuller1985,suzuki,sharma26} is given here briefly.
The weak rates are given as\\

\begin{equation}
\lambda=\frac{ln2}{K}\sum_i W_i\sum_j [B_{ij}({\rm GT})+B_{ij}({\rm F})]\phi_{ij}^{\alpha},
\end{equation}
where the constant $K = 6146 \pm 6$s \cite{haxton1995} is evaluated from superallowed Fermi transitions. The terms $i$ and $j$ are used for initial and final states, respectively. $W_i$ is termed as the statistical weight function, and $B_{ij}({\rm GT})$ and $B_{ij}({\rm F})$ \cite{brown1985, saxena2018} are GT and Fermi-reduced transition probabilities, respectively. The term $\alpha$ = ec, $\beta^+$ for electron capture, and $\beta^+$ decay, respectively. Now, $\phi_{ij}^{\alpha}$ \cite{langanke2001} is written as

\begin{equation}\label{eq1}
\phi_{ij}^{ec}=\int_{w_{min}}^{\infty}wp(Q_{ij}+w)^2F(Z,w)S_e(w)dw,
\end{equation}

\begin{equation}
\phi_{ij}^{\beta^+}=\int_{1}^{Q_{ij}}wp(Q_{ij}-w)^2F(-Z+1,w)[1-S_p(w)]dw,
\end{equation}
where, the terms $w$ and $p=\sqrt{w^2-1}$ denotes electron energy and momentum, respectively. The term $F(Z,w)$ is the Fermi function, and $S_e(w)$ and $S_p(w)$ are the Fermi-Dirac 
distributions for electrons and positrons, respectively. The lower limit of the integration in the eq. \ref{eq1} is $w_{min}=1$ if $Q_{ij} \geq -1$ and $w_{min}=|Q_{ij}|$ if $Q_{ij}<-1$ where $Q_{ij}$ is the $Q$ value of the transition which is given by

\begin{equation}
Q_{ij}=(M_p c^2-M_d c^2+E_i-E_f)/m_e c^2,
\end{equation}
where 
$M_p$ and $M_d$ denote the nuclear masses of parent and daughter nuclei, respectively, and 
$E_i$ and $E_f$ denote the excitation energies of the initial and final states, respectively. The term $S_e(w)$ is given by
\begin{equation}\label{eqmu}
S_e=\frac{1}{exp(\frac{E_e- \mu_e}{kT})+1},
\end{equation}
where $\mu_e$ is the electron chemical potential and $E_e$ is the electron energy. For the case of $S_p$, the $\mu_e$ in eq. \ref{eqmu} is replaced by $\mu_p$ where $\mu_p=-\mu_e$ is the positron chemical potential. The $\mu_e$ is calculated by the density expression as

\begin{equation}
\rho Y_e=\frac{1}{\pi^2 N_A}(\frac{m_e c}{\hbar})^3\int_0^\infty (S_e-S_p)p^2 dp,
\end{equation}
where $\frac{(m_ec)^3}{\pi^2\hbar^3 N_A}=2.923 \times 10^6 \text{g cm}^{-3}$ and $\rho$ and $Y_e$ are the density and baryon ratio, respectively. The term $S_p$ is subtracted in the equation to cancel out the effect of positrons.

Further, the statistical weight function is 
given as,
\begin{equation}
W_i=(2 J_i+1)e^{-E_i/kT}/\sum_i (2 J_i+1)e^{-E_i/kT},
\end{equation}
where $J_i$ denotes the angular momentum of the initial state. Further, $B_{ij}({\rm GT})$ and $B_{ij}({\rm F})$ are defined as
\begin{equation}
B_{ij}({\rm GT})=(g_A/g_V)^2 \frac{1}{2J_i+1}|<f||\sum_k\sigma^k t_+^k||i>|^2,
\end{equation}

\begin{equation}
B_{ij}({\rm F})= \frac{1}{2J_i+1}|<f||\sum_k t_+^k||i>|^2.
\end{equation}

Here, 
$g_A$ and $g_V$ denote the axial vector and vector coupling constants, respectively. The $g_A^{eff}=qg_A=0.77\times 1.27=0.98$ is used instead of $g_A$, and $g_V=1.00$ is used in this work.

The Fermi function $F(Z,w)$ is written as
\begin{equation}
F(Z,w)=(2)(1+\gamma)e^{\pi{y}}\left(\frac{2pR}{\hbar}\right)^{2(\gamma-1)}\left(\frac{|\Gamma(\gamma+iy)|}{\Gamma(1+2\gamma)}\right)^2,
\end{equation}
where $p=\sqrt{w^2-1}$ and the auxiliary quantities $\gamma =\sqrt{1-(\alpha{Z})^2}$ and $y=(\alpha{Zw}/pc)$ with $\alpha=1/137$ being the fine structure constant.

\begin{figure}\label{spectra}
\includegraphics[width=85mm]{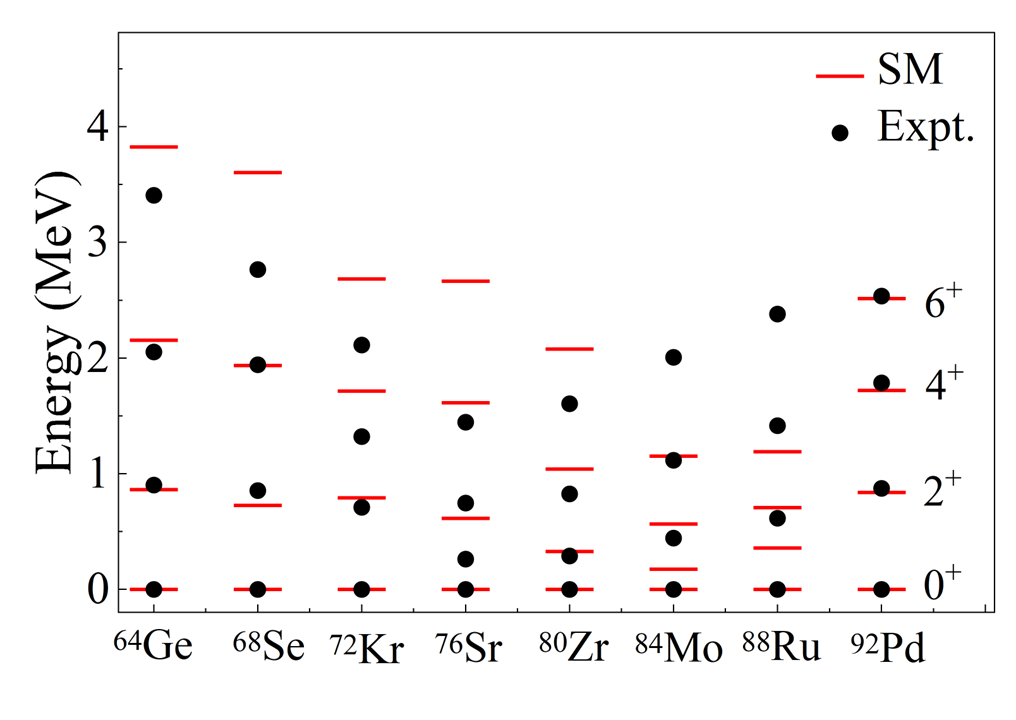}
	\caption{Comparison of experimental and shell-model calculated spectra using JUN45 effective interaction for $0^+$, $2^+$, $4^+$, $6^+$ states for $rp$-process waiting point nuclei. The experimental data are taken from \cite{NNDC}.}
    \label{spectra}
\end{figure}

\begin{figure*}\label{bgt_64}
 \includegraphics[width=82mm]{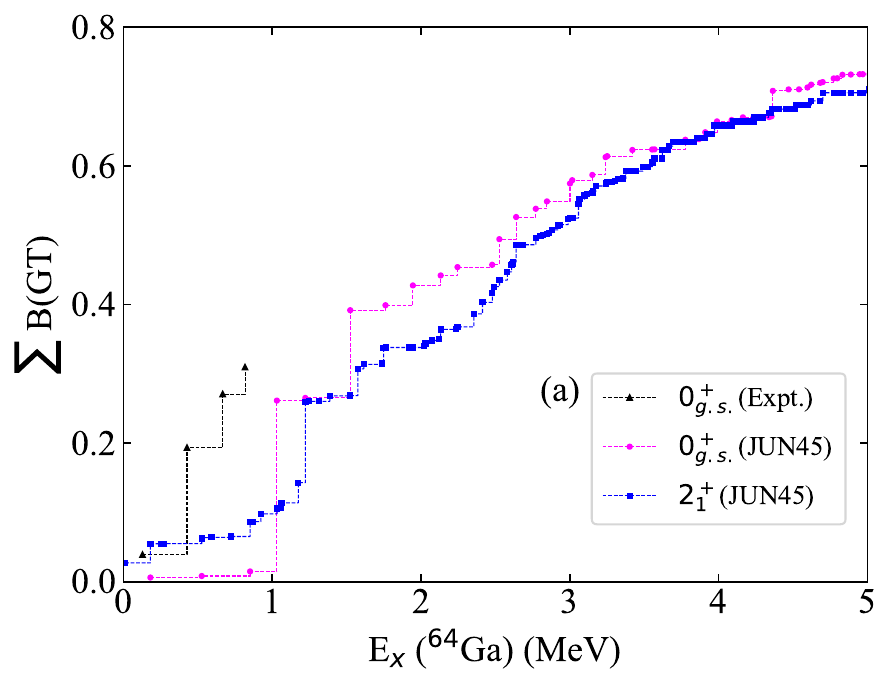}
\includegraphics[width=82mm]{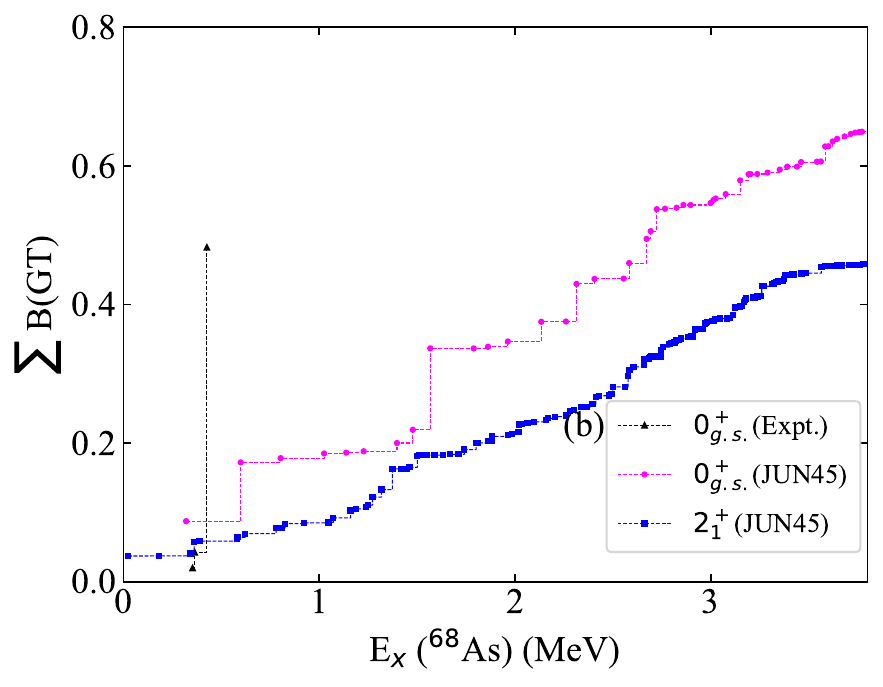}
\includegraphics[width=82mm]{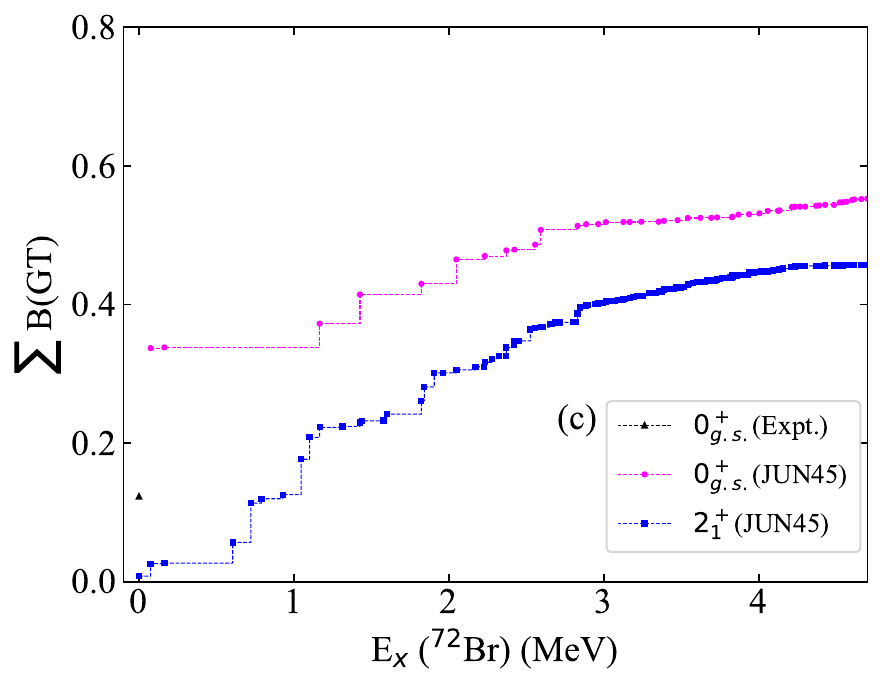}
\includegraphics[width=82mm]{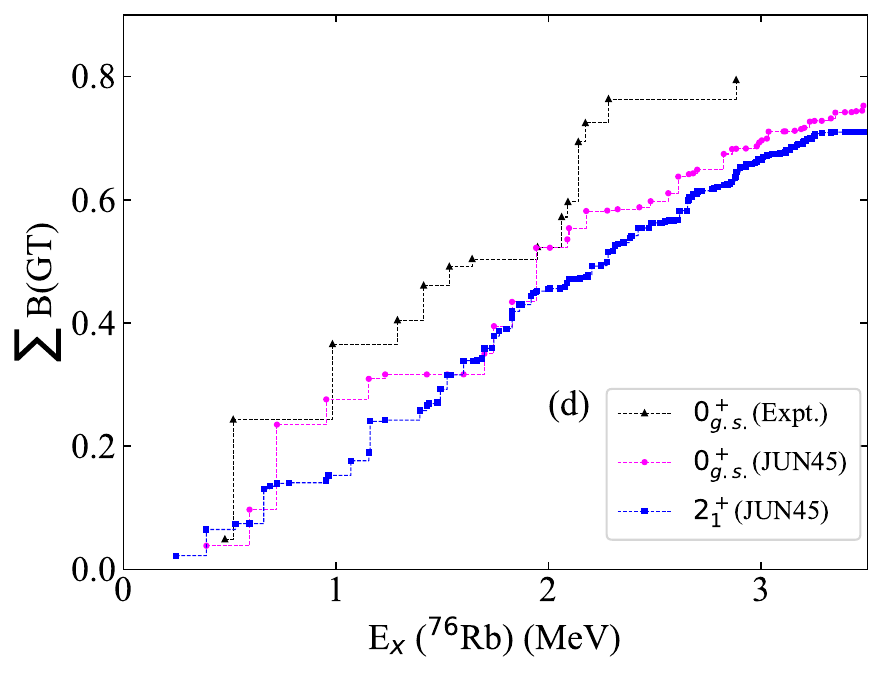}
\includegraphics[width=82mm]{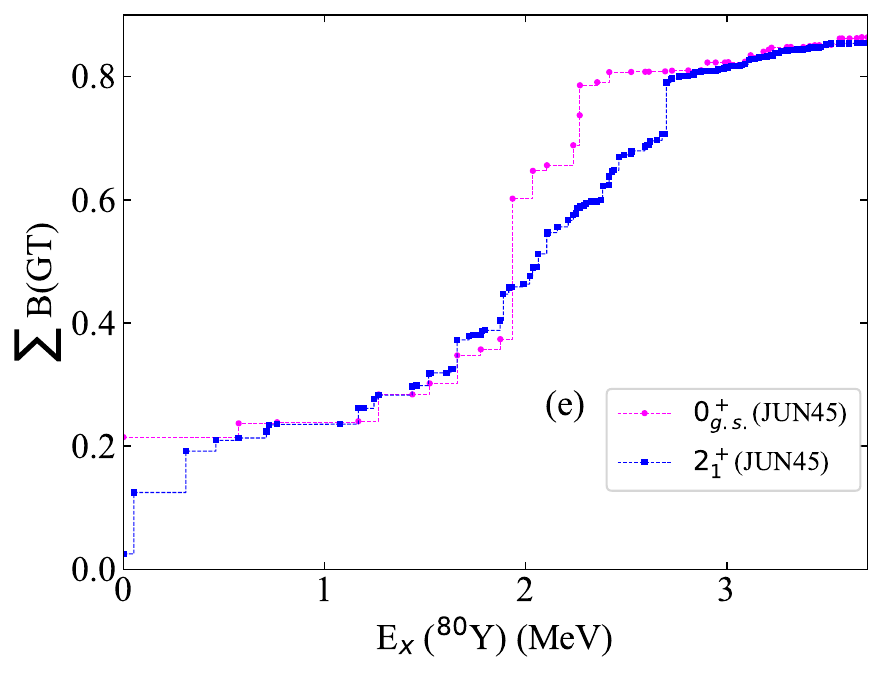}
\includegraphics[width=82mm]{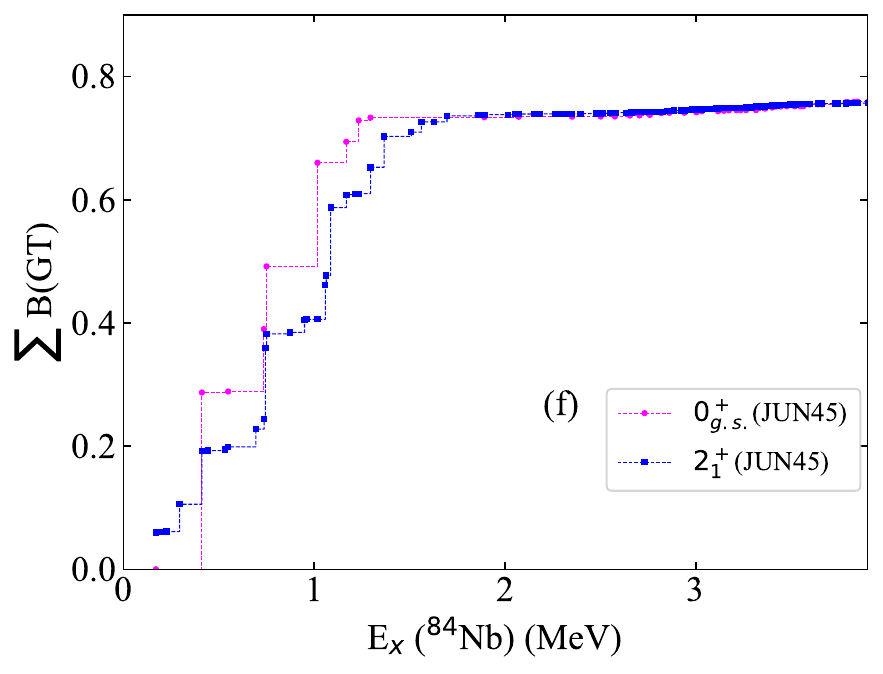}

	\caption{The cumulative Gamow-Teller transition strengths from the ground state ($0^+_{\mathrm{g.s.}}$) and first excited state ($2^+_1$) of the $rp$-process waiting-point nuclei (a) $^{64}$Ge \cite{singh2021}, (b) $^{68}$Se \cite{mccutchan2012}, (c) $^{72}$Kr \cite{piqueras2003}, (d) $^{76}$Sr \cite{farhan2009}, (e) $^{80}$Zr, and (f) $^{84}$Mo as a function of excitation energy in the daughter nuclei $^{64}$Ga, $^{68}$As, $^{72}$Br, $^{76}$Rb, $^{80}$Y, and $^{84}$Nb, respectively.\label{bgt_64}}
    \label{bgt_64}
\end{figure*}

\begin{figure*}\label{bgt_64_2}
\includegraphics[width=82mm]{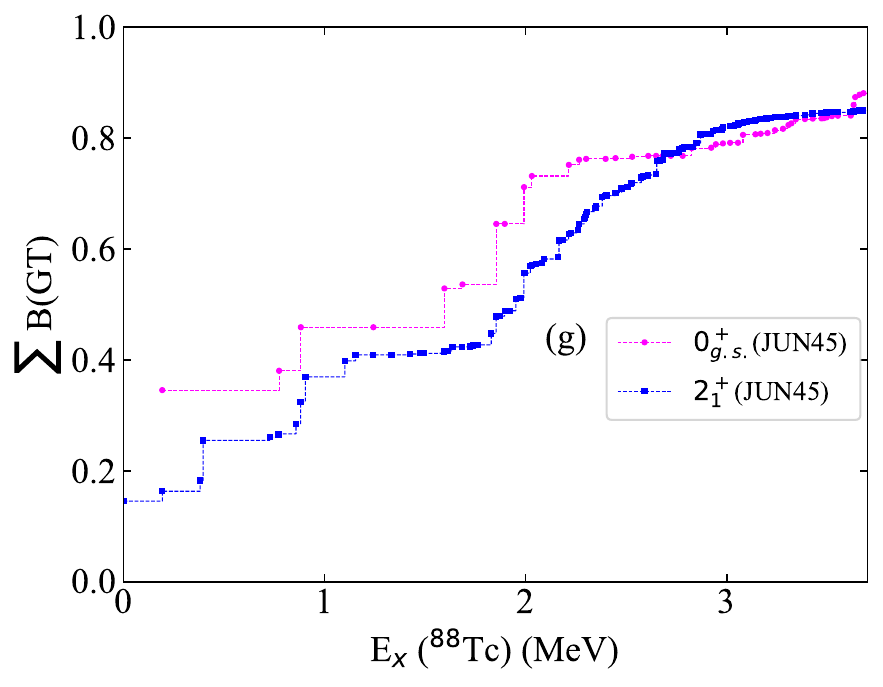}
\includegraphics[width=82mm]{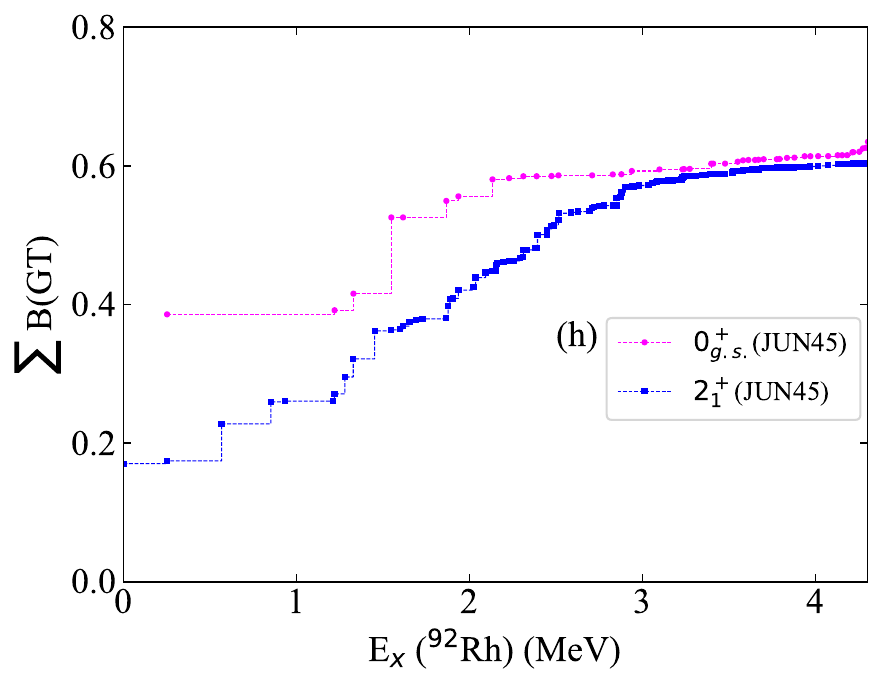}
\includegraphics[width=82mm]{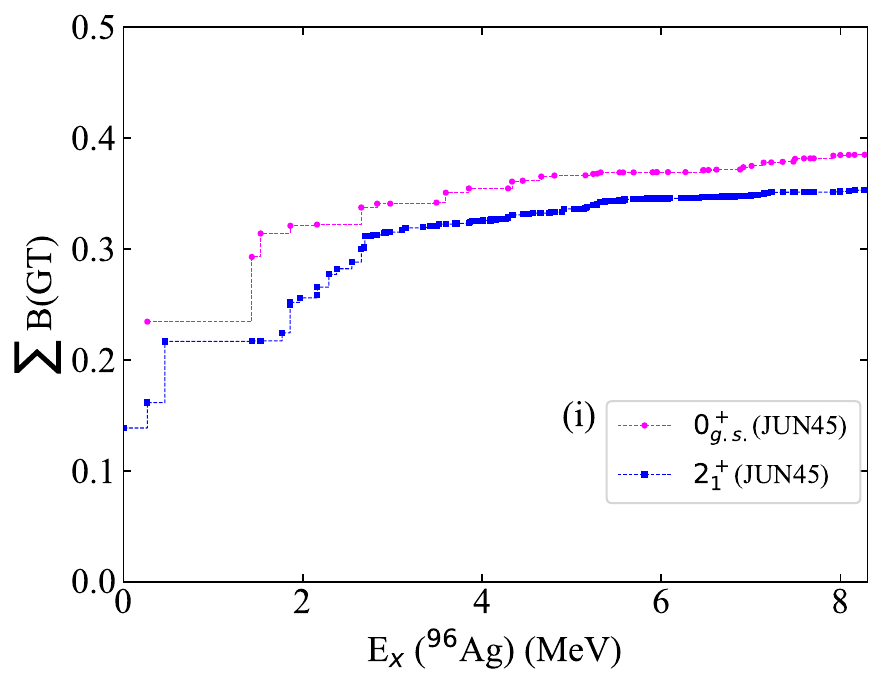}
\includegraphics[width=82mm]{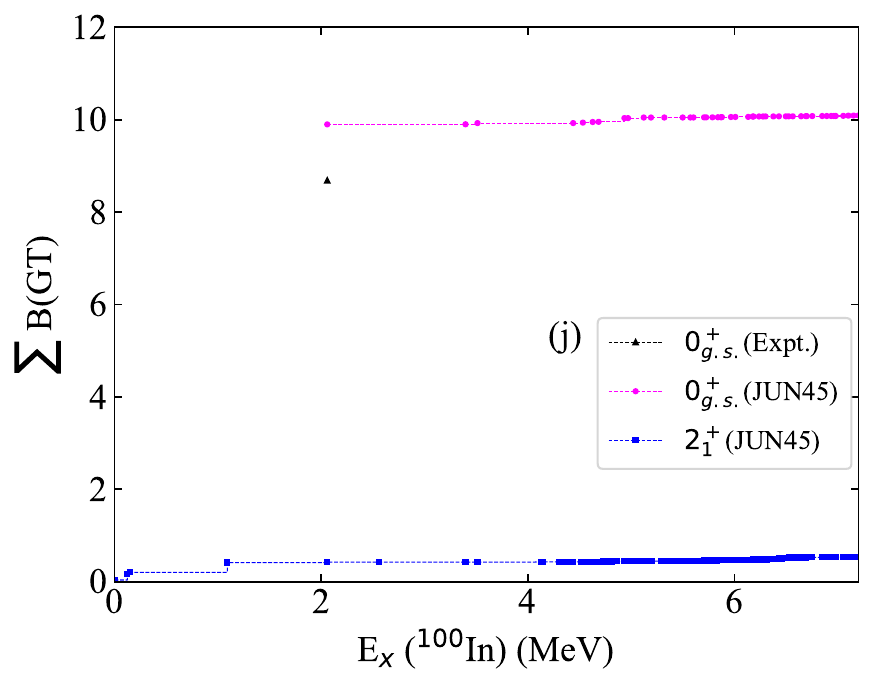}
\caption{The cumulative Gamow-Teller transition strengths from the ground state ($0^+_{\mathrm{g.s.}}$) and first excited state ($2^+_1$) of the $rp$-process waiting-point nuclei (g) $^{88}$Ru, (h) $^{92}$Pd, (i) $^{96}$Cd, and (j) $^{100}$Sn as a function of excitation energy in the daughter nuclei $^{88}$Tc, $^{92}$Rh, $^{96}$Ag, and $^{100}$In \cite{ludos2019}, respectively.}
    \label{bgt_64_2}
\end{figure*}

\begin{figure*}\label{rate_64}
 \includegraphics[width=82mm]{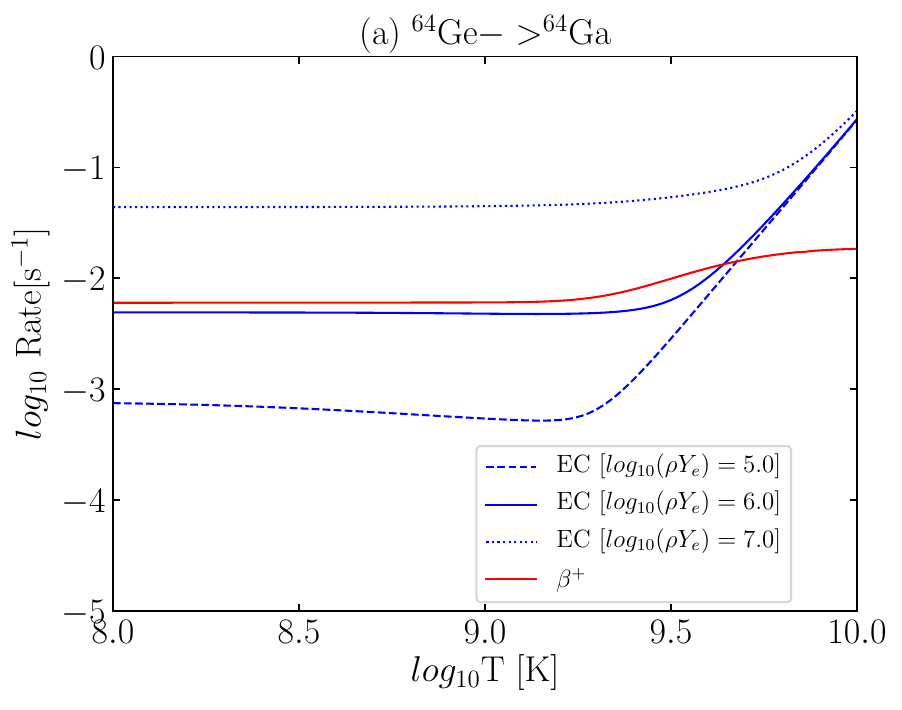}
  \includegraphics[width=82mm]{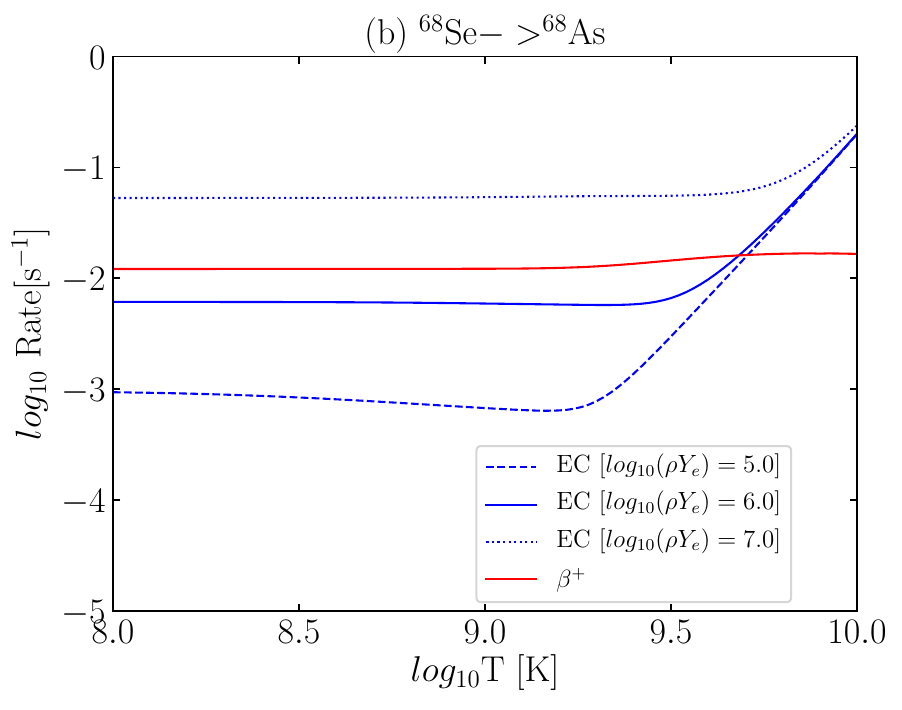}
   \includegraphics[width=82mm]{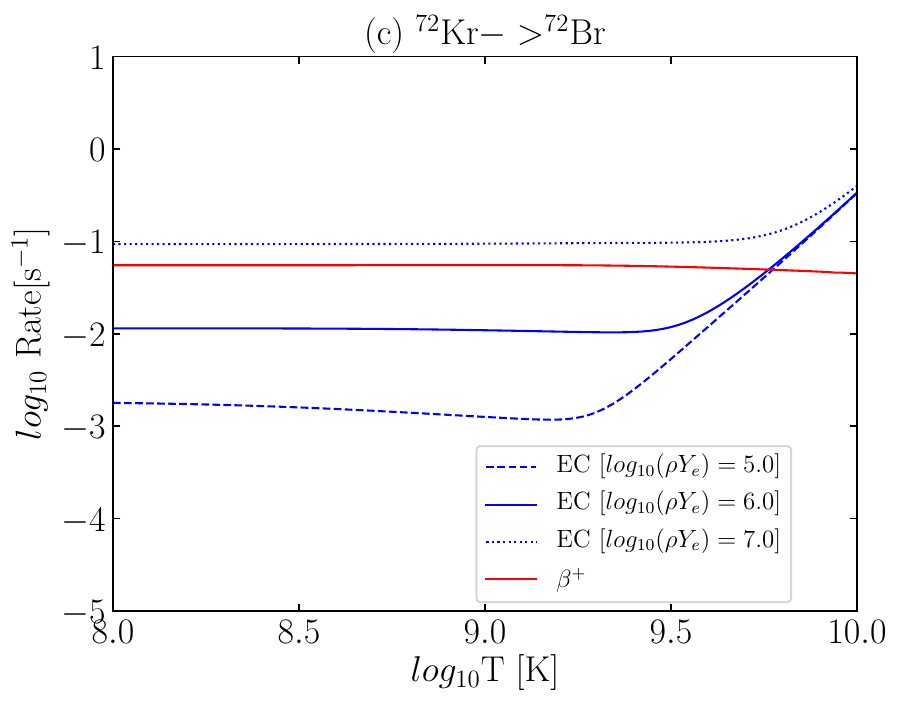}
    \includegraphics[width=82mm]{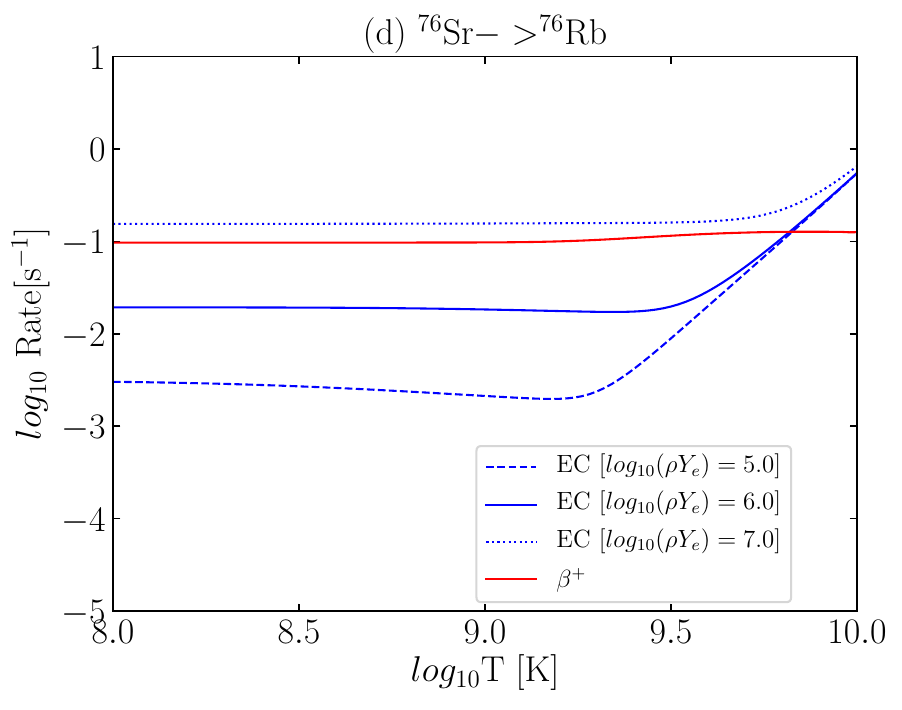}
     \includegraphics[width=82mm]{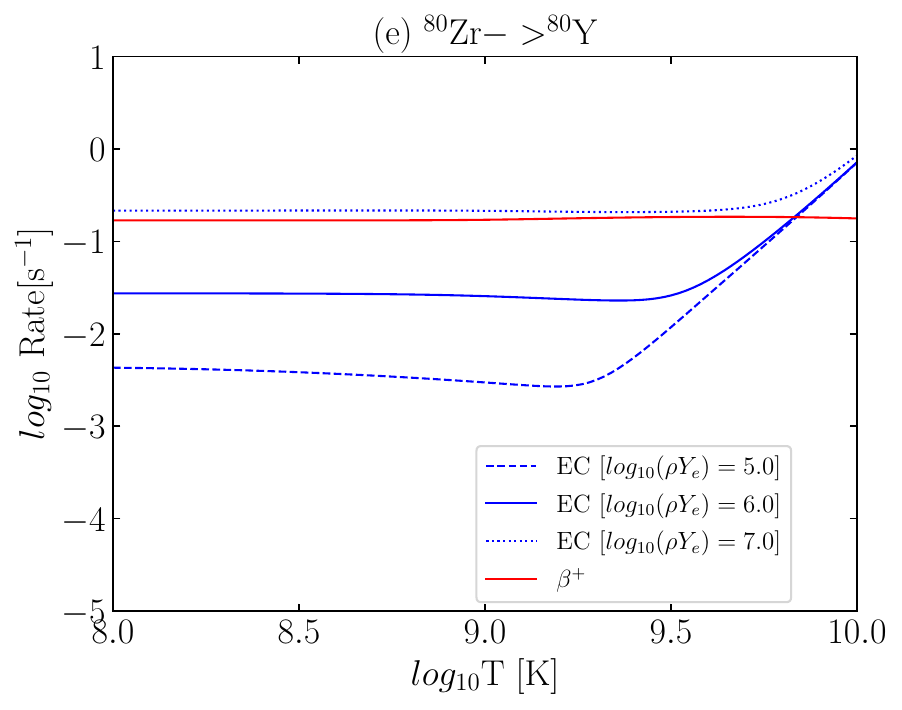}
      \includegraphics[width=82mm]{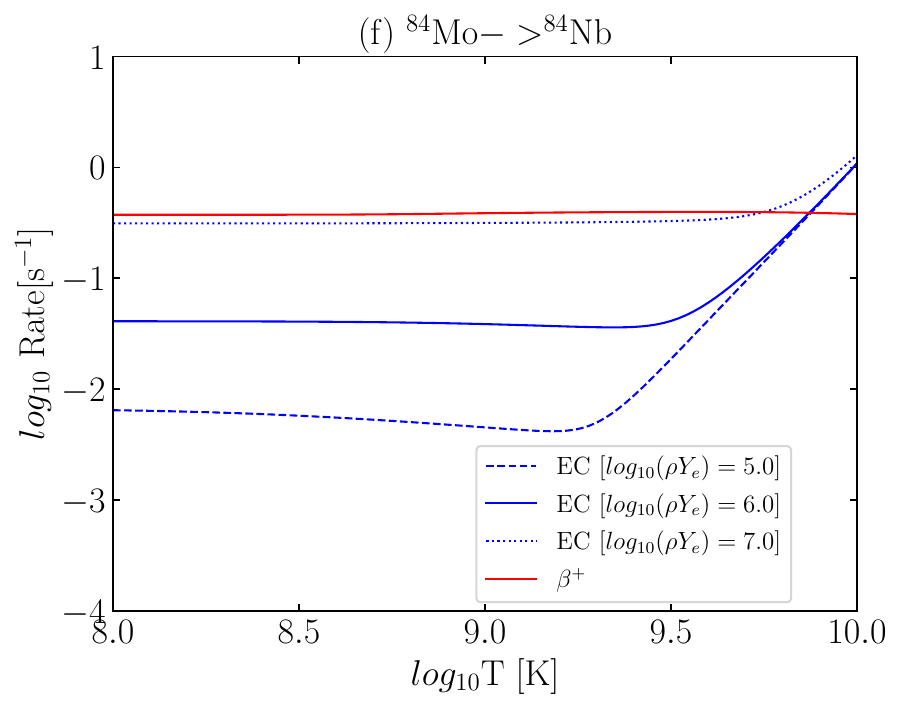}
	\caption{ Stellar electron-capture and $\beta^{+}$-decay rates for the $rp$-process waiting-point nuclei (a) $^{64}$Ge, (b) $^{68}$Se, (c) $^{72}$Kr, (d) $^{76}$Sr, (e) $^{80}$Zr, and (f) $^{84}$Mo as functions of temperature using shell-model excitation energies and Gamow-Teller strengths.\label{rate_64}}
    \label{rate_64}
\end{figure*}

\begin{figure*}\label{rate_64_2}
 \includegraphics[width=82mm]{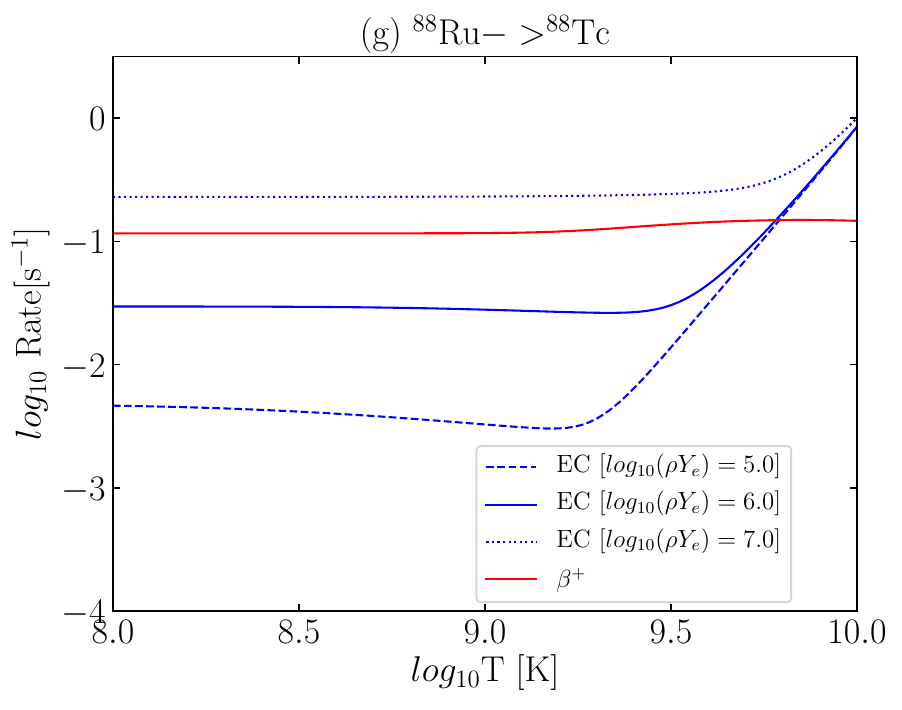}
  \includegraphics[width=82mm]{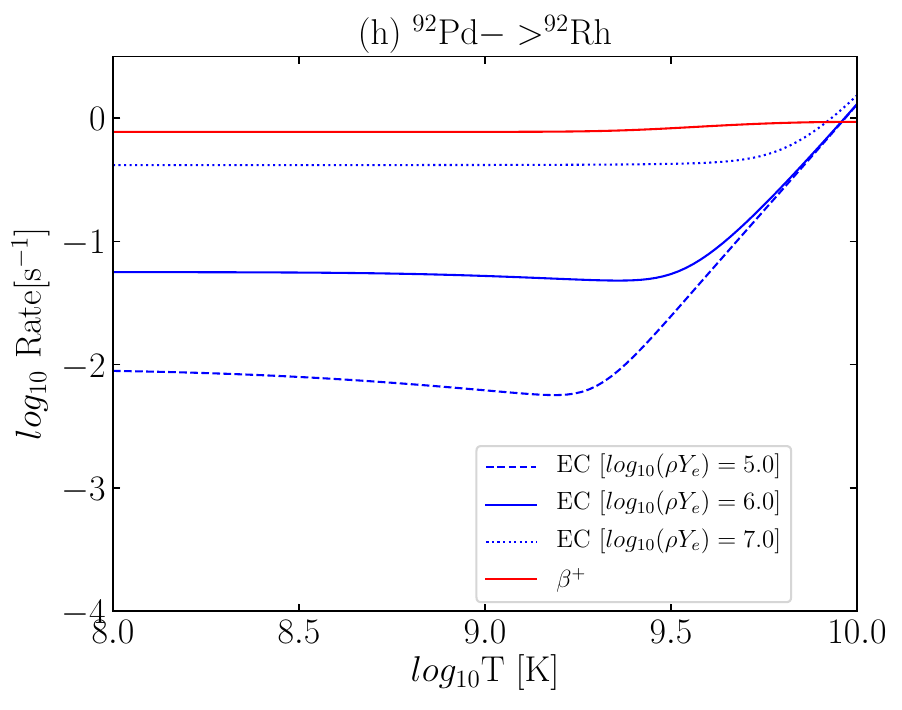}
  \includegraphics[width=82mm]{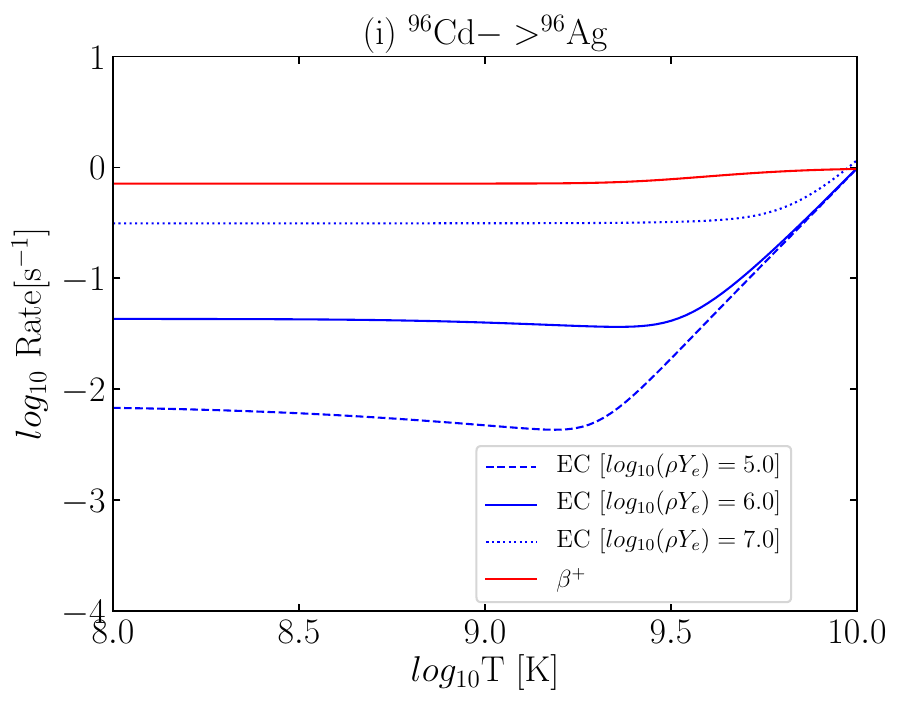}
  \includegraphics[width=82mm]{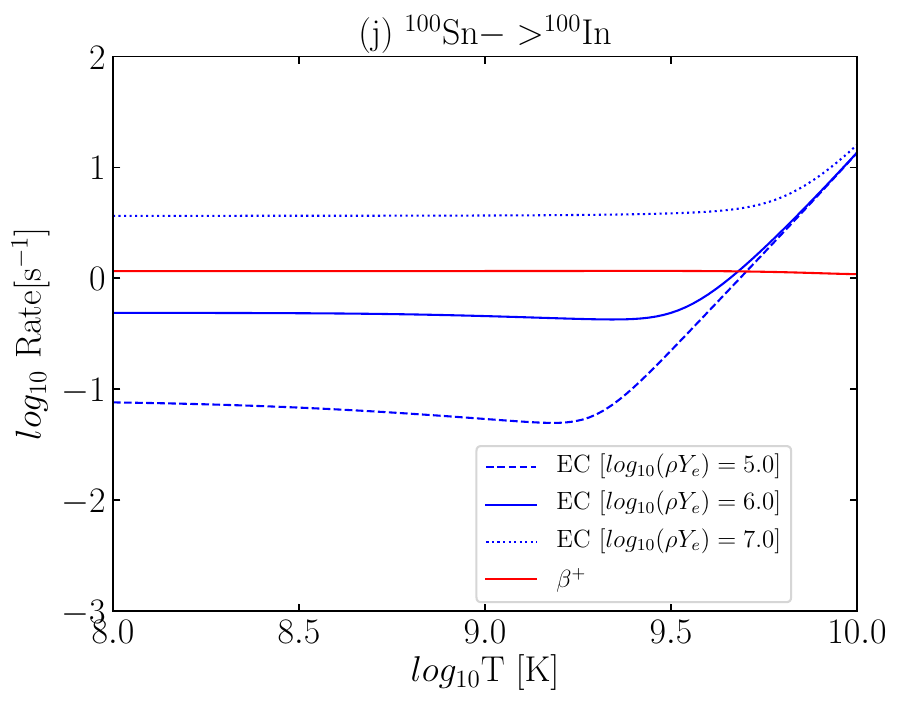}
	\caption{Stellar electron-capture and $\beta^{+}$-decay rates for the $rp$-process waiting-point nuclei  (g) $^{88}$Ru, (h) $^{92}$Pd, (i) $^{96}$Cd, and (j) $^{100}$Sn as functions of temperature using shell-model excitation energies and Gamow-Teller strengths.\label{rate_64_2}}
    \label{rate_64_2}
\end{figure*}

Furthermore, in stellar environments, the screening effects caused by degenerate electrons influence weak interaction rates. One such effect alters the threshold energy by modifying the chemical potential of the ions. The $Q$ value is modified as
\begin{equation}
Q_{ij}=Q_{ij}+\Delta Q_C,
\end{equation}
where $\Delta Q_C$ is given by

\begin{equation}
\Delta Q_C=\mu_C(Z_p)-\mu_C(Z_d),
\end{equation}
where $\mu_C(Z)$ is denoted as the Coulomb chemical potential. The detailed expressions for  $\mu_C(Z)$ can be found in \cite{ichimaru93,juo10}.\\

The second effect involves electron screening, where the chemical potential is altered due to the presence of surrounding electrons such as
\begin{equation}
\mu_e=\mu_e-V_s(0),
\end{equation}
where $V_s(0)$ is denoted as the Coulomb potential at origin, and $V_s(r)$ is written as
\begin{equation}
V_s(r)=Ze^2(2k_F)J(r).
\end{equation}

Here, $J(r)$ is 
given as
\begin{equation}
J(r)=\frac{1}{2k_Fr}\big[ 1-\frac{2}{\pi}\int\frac{\sin(2k_Fqr)}{q^2\epsilon(q,0)} dq \big],
\end{equation}
where $J(r)$ is evaluated 
using the analytic fitting formula as given in Ref. \cite{itoh2002}.

\begin{figure*}\label{rate_88_expt}
\includegraphics[width=82mm]{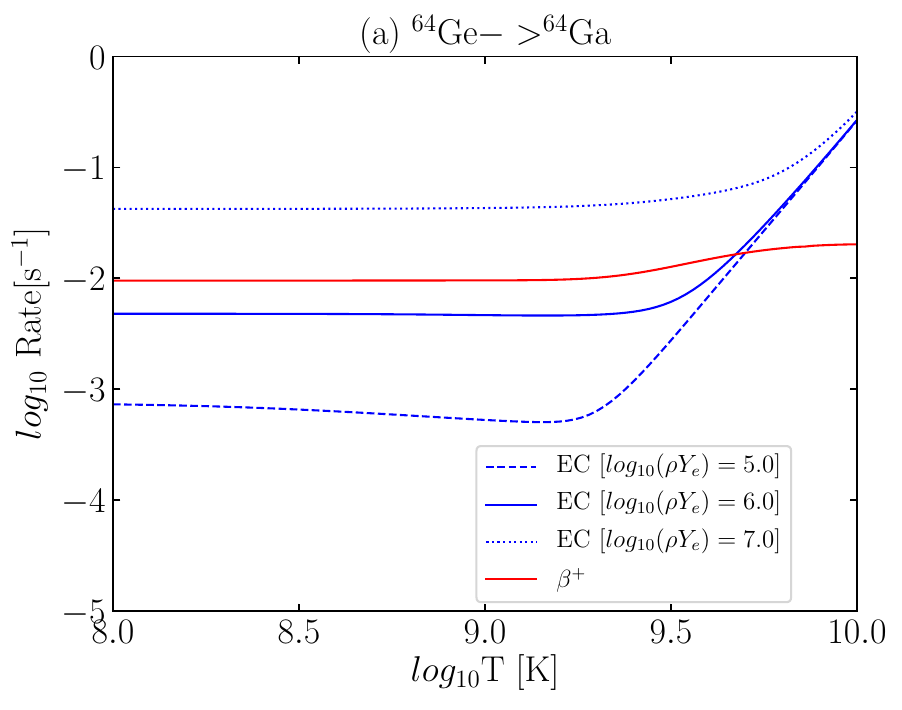}
\includegraphics[width=82mm]{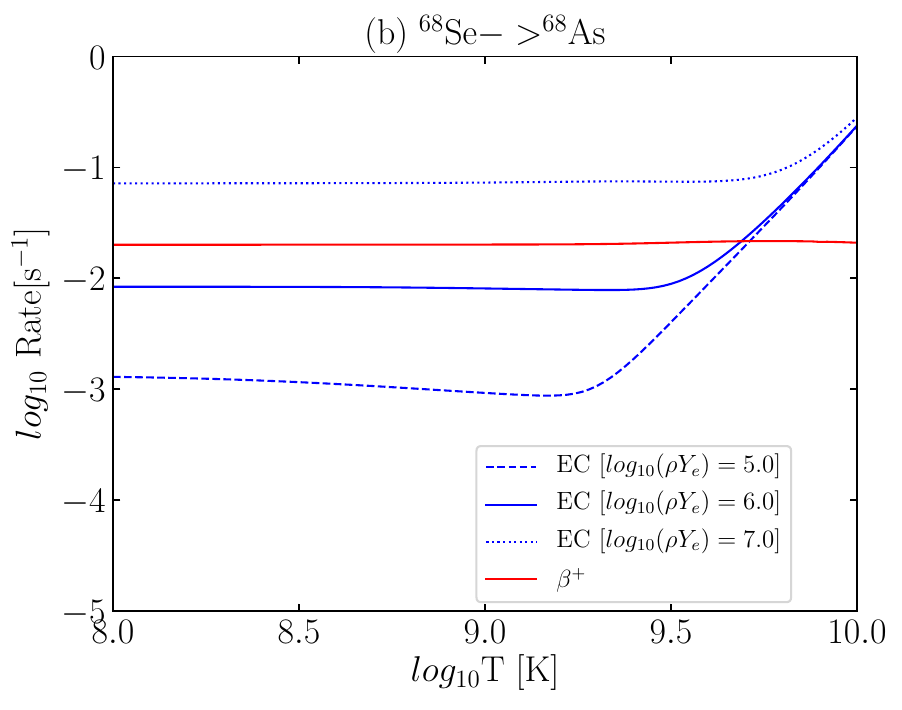}
\includegraphics[width=82mm]{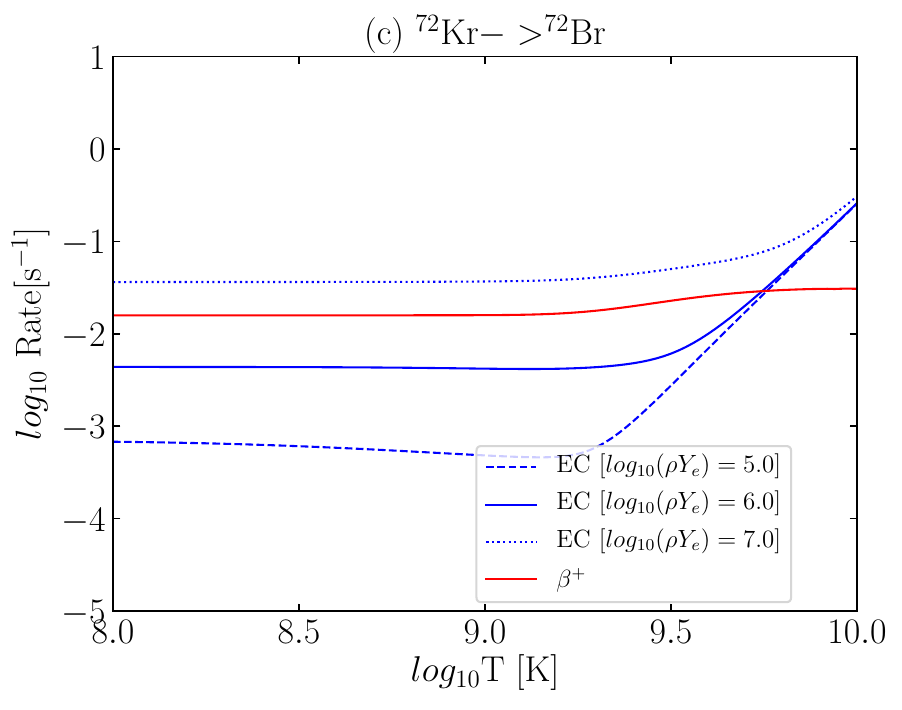}
\includegraphics[width=82mm]{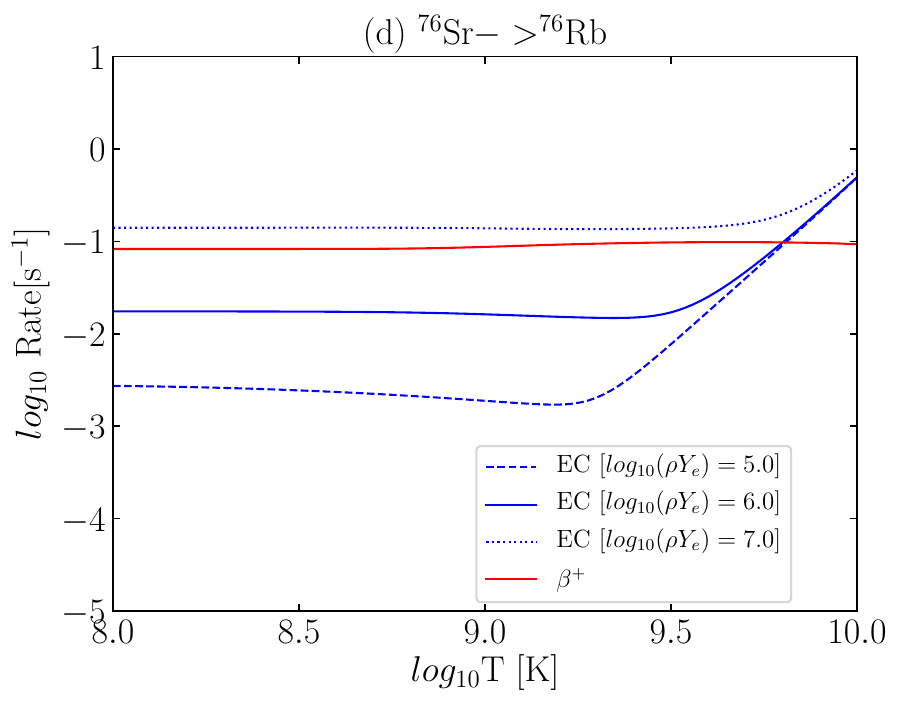}
  \includegraphics[width=82mm]{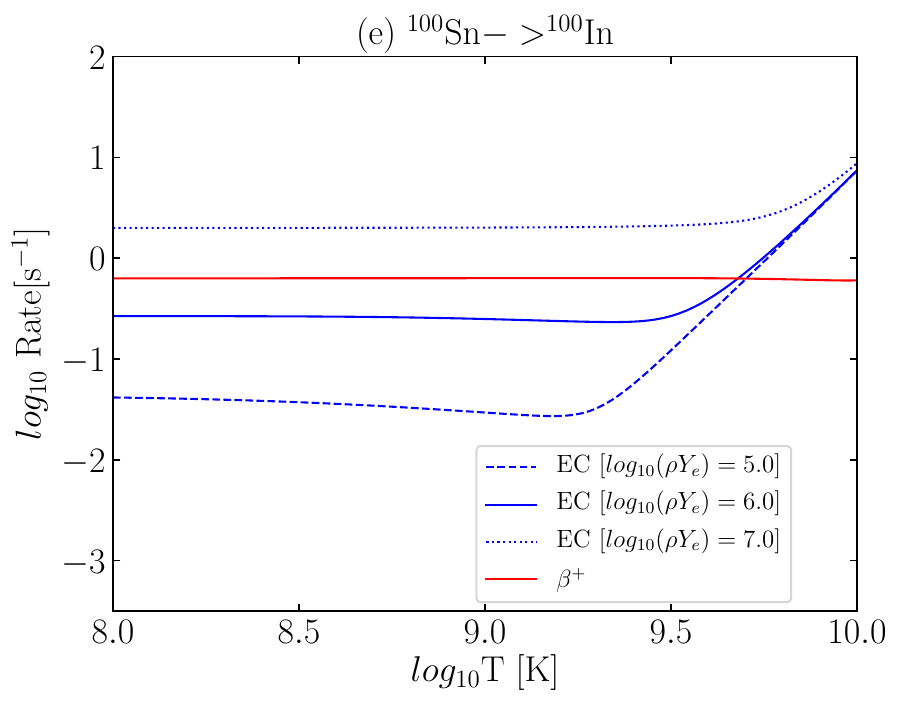}
	\caption{Stellar electron-capture and $\beta^{+}$-decay rates for the $rp$-process waiting-point nuclei  (a) $^{64}$Ge, (b) $^{68}$Se, (c) $^{72}$Kr, (d) $^{76}$Sr, and (e) $^{100}$Sn as functions of temperature using shell-model along with experimental excitation energies and Gamow-Teller strengths.\label{rate_88_expt}}
    \label{rate_88_expt}
\end{figure*}

\begin{figure}\label{half}
 \includegraphics[width=85mm]{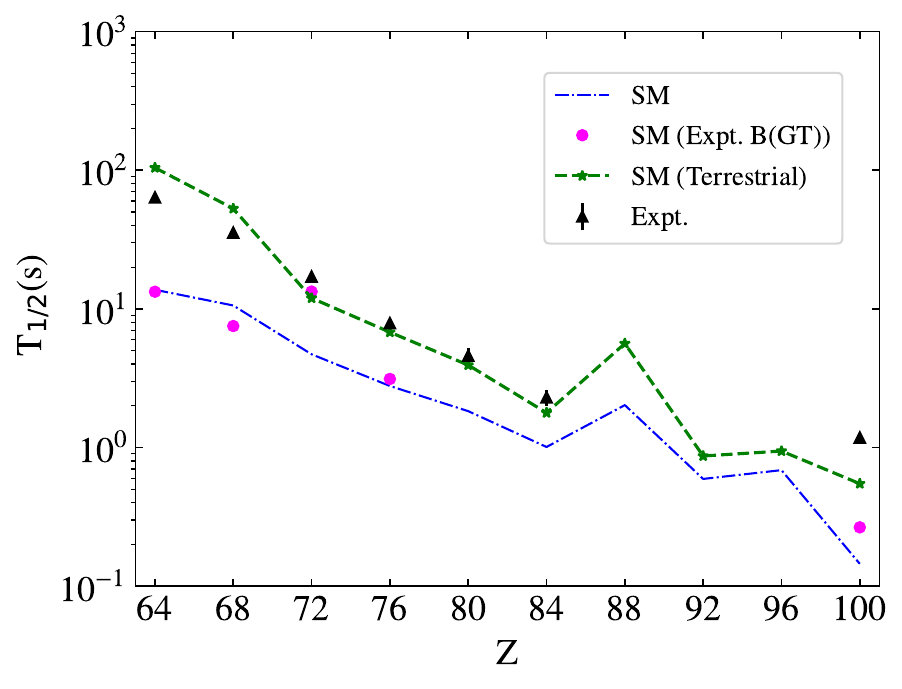}

	\caption{Comparison of the stellar shell model ($10^9$ K and $10^7$ g cm$^-3$) and experimental terrestrial half-lives \cite{robertson1974, ludos2019, baumann1994,piqueras2003,dessagne2004, ressler2000, stoker2009} for the $rp$-process waiting-point nuclei.}
    \label{half}
\end{figure}

 \section{Results and Discussion} \label{result}

In this work, we have calculated and analyzed the Gamow-Teller (GT) transition strengths and the stellar weak interaction rates for the $rp$-process waiting-point nuclei using the interacting shell model. We have used the JUN45 effective interaction \cite{honma2009} for most of the waiting-point nuclei studied here except $^{100}$Sn.  The JUN45 effective interaction comprises of model space $1p_{3/2}$, $0f_{5/2}$, $1p_{1/2}$ and $0g_{9/2}$ with $^{56}$Ni core.
The corresponding single-particle energies for these orbitals are -9.8280,  -8.7087, -7.8388, and -6.2617 MeV, respectively. No truncation is applied in the above-mentioned model space for $^{64}$Ge, $^{68}$Se, $^{92}$Pd, and $^{96}$Cd. However, $1p_{3/2}^{(2-4)}$, $0f_{5/2}^{(4-6)}$, $1p_{1/2}^{(0-2)}$ and $0g_{9/2}^{(0-4)}$ truncation is used for $^{72}$Kr, $^{76}$Sr, $^{80}$Zr, $^{84}$Mo, and $^{88}$Ru due to huge dimension of the Hamiltonian matrix.

This interaction is particularly useful for nuclei with $A \approx 63-96$, and has been applied to study the structure of these nuclei. In many cases, a rather good agreement is obtained for the spectroscopy of low-lying states, except for nuclei with large deformations \cite{honma2009}. To show this, we have calculated the energy spectra for yrast $0^+$, $2^+$, $4^+$ and $6^+$ states and $B({\rm E2}: 2^+_1 \rightarrow 0^+_{\rm g.s.})$ values corresponding $rp$-process waiting point nuclei. The comparison between shell-model and experimental energy spectra is shown in Fig. \ref{spectra} for $^{64}$Ge, $^{68}$Se, $^{72}$Kr, $^{76}$Sr, $^{80}$Zr, $^{84}$Mo, $^{88}$Ru and $^{92}$Pd. In the case of $^{64}$Ge and $^{68}$Se, the $2^+$ and $4^+$ levels are reproduced within 0.1-0.2 MeV energy. Similarly, the energy spectra for $0^+$, $2^+$, $4^+$ and $6^+$ levels is reproduced very well for $^{92}$Pd which lies close to $N=Z=50$. The agreement deteriorates in the middle for nuclei from $^{72}$Kr to $^{88}$Ru where truncation is applied. The energy of $2^+$ state drops from 0.902 in case of $^{64}$Ge to 0.289 in $^{80}$Zr which shows the maximum collectivity. The shell-model energy spectra is too stretched for these nuclei and shows less collectivity due to truncation of the model space. This effect can also be seen in $B$(E2) values which are given in Table \ref{table1}. The calculated $B$(E2) values in this table are obtained with effective charges $e_p=1.5, e_n =1.1$. 
 The $B$(E2) values for $^{64}$Ge obtained by the shell model lies within the experimental uncertainty and it is only 20\% above the experimental values in the case of $^{68}$Se. This agreement changes for the nuclei computed in the truncated model space. The measured $B$(E2) value increases by almost by a factor of six from $^{64}$Ge to $^{76}$Sr, showing the rapid onset of deformation near $N=Z \approx 38-40$. The shell-model calculations does not follow this trend and gives about 46\%, 18\% and 46\% of the experimental values for $^{72}$Kr, $^{76}$Sr and $^{80}$Zr.

The GWBXG effective interaction is used in the case of $^{100}$Sn. The GWBXG effective interaction comprises of the $0f_{5/2}$, $1p_{3/2}$, $1p_{1/2}$, and $0g_{9/2}$ proton orbitals, as well as $1p_{1/2}$, $0g_{9/2}$, $0g_{7/2}$, $1d_{5/2}$, $1d_{3/2}$, and $2s_{1/2}$ neutron orbitals with $^{66}$Ni core where the corresponding single-particle energies (in MeV) are taken as $-5.322$, $-6.144$, $-3.941$, and $-1.250$ for proton orbitals, and $-0.696$, $-2.597$, $5.159$, $1.830$, $4.261$, and $1.741$ for neutron orbitals, respectively. In this effective interaction, initially, the 974 two-body matrix elements (TBMEs) were obtained from the bare G-matrix based on the H7B potential \cite{hosaka1985}. Later, the interaction is further renormalized by incorporating core-polarization corrections, where the 65 proton TBMEs are replaced with fitted effective values reported in Ref. \cite{ji1988} and the TBMEs coupling the $\pi(1p_{1/2}, 0g_{9/2})$ with $\nu(1d_{5/2}, 2s_{1/2})$ and $\nu(1p_{1/2}, 0g_{9/2})$ orbitals are adopted from Refs. \cite{gloeckner1975, serduke1976}. Here, we have applied truncation in the above model space and allowed a maximum of two neutrons in each orbital above $N=50$. Further, the shell-model diagonalization code KSHELL \cite{shimizu2019} is used for these calculations.  The shell-model results of B(E2) values are shown in the Table \ref{table1}.

Figures \ref{bgt_64}(a-f)  and  \ref{bgt_64_2}(g-j) show the calculated Gamow-Teller strengths for the $rp$-process waiting point nuclei. The GT strengths are calculated using the interacting shell model with the JUN45 effective interaction for nuclei from $^{64}$Ge to $^{96}$Cd, while the GWBXG interaction is employed for $^{100}$Sn. The figures show the calculated cumulative sum of the GT strengths from the ground state $0^+$ and the first excited state $2_1^+$ of the parent nucleus to various excited states of the daughter nucleus. These GT strengths are also compared with the experimental data wherever available. 

\begin{table}
		\centering
		\label{table1}
\caption{Comparison between shell-model (SM) and experimental $B$(E2) values with effective charges ($e_p=1.5, e_n =1.1$). The $B$(E2)  values are in units of e$^2$fm$^4$.}\label{table1}
\begin{ruledtabular}
			\begin{tabular}{lccccccccccc}

				Transition  & Expt.  &SM  \T\B\\\hline\T
 
                $^{64}$Ge($2^+_1$ $\rightarrow$ $0^+_{\rm g.s.}$)  &410(60) \cite{obertelli2009} &  379.83\T \\
                $^{68}$Se($2^+_1$ $\rightarrow$ $0^+_{\rm g.s.}$)  &438(58) \cite{obertelli2009} &  527.95\T \\ 
                $^{72}$Kr($2^+_1$ $\rightarrow$ $0^+_{\rm g.s.}$)  &810(150) \cite{iwasaki2014} & 375.02 \T \\ 
                $^{76}$Sr($2^+_1$ $\rightarrow$ $0^+_{\rm g.s.}$)  &2390(240) \cite{llewellyn2020} & 430.94 \T \\ 
                $^{80}$Zr($2^+_1$ $\rightarrow$ $0^+_{\rm g.s.}$)  &1910(180) \cite{llewellyn2020} &  882.81\T \\

    	\end{tabular}
		\end{ruledtabular}
	\end{table}

Our shell-model calculations show fragmentation of the GT strengths in nuclei with $A$ = 64-84.  
The GT strength is distributed over the ground and several excited states of the daughter nucleus rather than being concentrated in a single transition, which shows strong configuration mixing in these waiting-point nuclei. Such distribution of the GT strengths over several daughter states becomes extremely important in the determination of the stellar weak rates because the contribution of the transitions to the high-lying states becomes very important at high temperatures. 
For the case of the $^{100}$Sn nucleus, on the contrary, the strong low-lying GT strength is observed, which shows the doubly semi-magic nature of $^{100}$Sn. This behavior can also be seen in other heavier waiting-point nuclei like $^{88}$Ru, $^{92}$Pd and $^{96}$Cd, where a single transition to a low-lying $1^+$ state carries a large fraction of the GT strength.

 The experimental data of GT strengths 
are only available for $^{64}$Ge, $^{68}$Se, $^{72}$Kr, $^{76}$Sr and $^{100}$Sn waiting-point nuclei.
The behavior of the distribution of the GT strength in these nuclei agrees rather well with that obtained in the shell-model calculations.  

Figures \ref{rate_64}(a-f) and \ref{rate_64_2}(g-j) show the computed electron capture and $\beta^+$ decay rates as functions of temperature for the waiting-point nuclei with mass numbers $A = 64–100$. 
These decay rates are calculated using purely shell-model calculations as inputs, such as excitation energies and Gamow-Teller strengths. Here, we have calculated 
contributions from both $\beta^+$ decay and electron capture processes in the total decay rates of the 
waiting-point nuclei, and these decay rates are calculated over a wide range of temperature and density which is relevant to the X-ray bursts and accreting neutron star environments. The thermal population of excited states is also taken into account for these decay rate calculations.

At low temperatures, the decay rates are dominated by ground-state transitions, which leads to suppressed and constant decay rates. However, with further increase in temperature, the excited states of parent nuclei also contribute due to thermal population of these states. The contribution from these states significantly enhances the electron capture rates,
while the $\beta^+$ decay rates are affected moderately.
This difference is due to the difference in the effective $Q$ values and the available phase space. At higher temperatures, the electron capture rates increase rapidly and exceed the $\beta^+$ decay rates. 

The variation of these decay rates is also given at different values of densities, i.e., $\log_{10}(\rho Y_e) = 5.0, 6.0$ and 7.0. As the density increases, the electron capture rates increase because, with an increase in density, the electron chemical potential increases, which further increases the phase space available for 
electron capture. At $\log_{10}(\rho Y_e) = 7.0$, the total decay rate is dominated by electron capture rather than 
$\beta^+$ decay process for most of the nuclei studied here.  
Note that the $\beta^+$ decay rates have an extremely weak density dependence. 
 
The $\beta^+$ decay rate 
is almost independent of temperature and density.
On the other hand, electron capture rates depend both on
temperature and density. 
The electron capture rates are strongly suppressed at lower densities and temperatures due to limited phase space and increase as the density increases because of the 
increase of phase space.

Figure \ref{rate_88_expt} shows the electron capture and $\beta^+$ decay rates of the $ rp$-process waiting-point nuclei for which experimental data are available;  $^{64}$Ge, $^{68}$Se, $^{72}$Kr, $^{76}$Sr and $^{100}$Sn. For the calculation of these decay rates, the shell-model inputs for excitation energies and GT strengths are replaced by available experimental data. 
These rate plots agree well with  those of shell model data only. The small discrepancies arise from the uncertainties in the placement of low-lying GT strengths and excitation energies of the daughter states. Thus, the comparison between the two provides 
confidence that the shell-model calculations can reliably predict weak interaction rates also for the case, in which
experimental data is not available.  

Figure \ref{half} shows the comparison between experimental and the shell-model-calculated half-life values for the 
$rp$-process waiting-point nuclei. 
While the experimental half-life values are the terrestrial ones,
the shell model half-life values are calculated for both terrestrial and stellar conditions. The stellar half-lives are evaluated at a high temperature and density, i.e., $10^9$ K and $10^7$ g cm$^{-3}$, whereas the terrestrial half-lives correspond to $T=0$ and zero density. Here, the shell model half-lives shown in blue and magenta are calculated using purely theoretical calculations and using experimental data for GT strengths and excitation energies wherever they were available, respectively.  The shell-model terrestrial half-lives are shown in green. Due to the scarcity of experimental data for these nuclei, all allowed GT transitions below the $Q$-value are included in the calculation of the terrestrial half-lives. 

The shell-model terrestrial half-lives closely follow the experimental half-lives along the chain. This shows that we are getting good inputs for decay rates, i.e., GT strengths and $Q$-values even in the truncated model spaces despite the underestimation of the $B({\rm E2})$ values.  However, the effective stellar half-life values of the $rp$-process waiting-point nuclei differ substantially from the terrestrial half-life values because of thermal population of the states. The reduced half-life values indicate acceleration of matter flow through the waiting points and reduction of the $rp$-process timescale.  

\section{Summary and Conclusions} \label{Conclusion}

In the present work, the large-scale shell model calculations have been performed to study the weak interaction properties of $rp$-process waiting point nuclei under astrophysical conditions. The GT strengths, the corresponding excitation energies, and the weak interaction rates that include both electron capture and $\beta^+$ decay are 
evaluated using the interacting shell model with JUN45 and GWBXG effective interactions.

The calculated yrast spectra and $B({\rm E2: 2_1^+ \rightarrow 0^+_{\rm g.s.}})$ values are reproduced well for $^{64}$Ge and $^{68}$Se, and the energy spectra for $^{92}$Pd is also close to the experimental spectra. In the truncated model space the calculated energy spectra and $B$(E2) values are deviating from the experimental data. However, the shell-model terrestrial half-lives follow the
experimental values closely along the chain, which supports the reliability of the GT strengths and $Q$ values used in the rate calculations.

The feature of GT strength distributions obtained by the shell model is rather consistent with
the available experimental data.
While fragmentation in the GT-strength due to strong configuration mixing is observed in lighter nuclei, the heavier nuclei near and at the doubly magic nucleus $^{100}$Sn show an increasing concentration of strength in a few low-lying states because of the increasing role of the $g_{9/2}$ orbital. 
    
The calculated weak interaction rates show a clear dependence on the temperature and density of the surrounding environment. At lower temperature and density, the total decay rates are dominated by the $\beta^+$ decay rates because only ground states contribute 
to the decay. However, as the temperature increases, the thermal population of excited states takes place, which increases the total decay rates, and the electron capture process also starts to contribute. 
When one moves towards higher densities, the chemical potential of the degenerate electrons increases, which further increases the phase space for the electron capture process, and this process starts to dominate over $\beta^+$ decay  for most of the nuclei. 

These results for the weak interaction rates show the importance of the thermal population of the excited states. Thus, one can not rely on the terrestrial half-life values for the evaluation of weak interaction rates in the stellar environment.
This highlights the necessity of microscopic state-by-state calculation of the weak interaction properties in the stellar environment. These reported shell model results for the weak interaction rates provide  
improved inputs for the astrophysical model and are predicted to have a direct impact on the time scale and abundance pattern of the astrophysical environment.

 \section*{Acknowledgement}
 This work is supported by a research grant from ANRF (India), ANRF/ARGM/2025/001130/TS. We acknowledge the National Supercomputing Mission (NSM) for providing computing resources of ‘PARAM Ganga’ at the Indian Institute of Technology Roorkee.

\end{document}